\documentclass{article}
\usepackage[T1]{fontenc}
\usepackage{tgpagella}

\newcommand{\cE}{\mathcal{E}}
\newcommand{\cB}{\mathcal{B}}

\usepackage{a4}
\usepackage{array}
\usepackage{tabularx}
\usepackage{graphicx}
\usepackage{amsmath,amssymb,amsthm,mathtools}
\usepackage{paralist}
\usepackage{bm}
\usepackage{bbm}
\usepackage{xspace}
\usepackage{url}
\usepackage{fullpage, prettyref}
\usepackage{boxedminipage}
\usepackage{wrapfig}
\usepackage{ifthen}
\usepackage{color}
\usepackage{xcolor}
\usepackage{framed}
\usepackage[pagebackref,letterpaper=true,colorlinks=true,pdfpagemode=none,urlcolor=blue,linkcolor=blue,citecolor=violet,pdfstartview=FitH]{hyperref}
\usepackage[nameinlink]{cleveref}
\usepackage{fullpage}
\usepackage{esvect}
\usepackage{mdframed}
\usepackage{thmtools}
\usepackage{thm-restate}

\newtheorem{theorem}{Theorem}[section]

\newtheorem{lemma}[theorem]{Lemma}
\newtheorem{claim}[theorem]{Claim}

\newtheorem{definition}[theorem]{Definition}

\newtheorem{fact}[theorem]{Fact}

\newtheorem{remark}[theorem]{Remark}

\newcommand{\ignore}[1]{}

\newcommand{\Sec}[1]{\hyperref[sec:#1]{\Cref*{sec:#1}}} %
\newcommand{\Eqn}[1]{\hyperref[eq:#1]{(\ref*{eq:#1})}} %
\newcommand{\Fig}[1]{\hyperref[fig:#1]{Fig.\,\ref*{fig:#1}}} %
\newcommand{\Tab}[1]{\hyperref[tab:#1]{Tab.\,\ref*{tab:#1}}} %
\newcommand{\Thm}[1]{\hyperref[thm:#1]{Theorem\,\ref*{thm:#1}}} %
\newcommand{\Fact}[1]{\hyperref[fact:#1]{Fact\,\ref*{fact:#1}}} %
\newcommand{\Lem}[1]{\hyperref[lem:#1]{Lemma\,\ref*{lem:#1}}} %
\newcommand{\Prop}[1]{\hyperref[prop:#1]{Prop.~\ref*{prop:#1}}} %
\newcommand{\Cor}[1]{\hyperref[cor:#1]{Corollary~\ref*{cor:#1}}} %
\newcommand{\Conj}[1]{\hyperref[conj:#1]{Conjecture~\ref*{conj:#1}}} %
\newcommand{\Def}[1]{\hyperref[def:#1]{Definition~\ref*{def:#1}}} %
\newcommand{\Alg}[1]{\hyperref[alg:#1]{Alg.~\ref*{alg:#1}}} %
\newcommand{\Obs}[1]{\hyperref[obs:#1]{Obs.~\ref*{obs:#1}}} %
\newcommand{\Ex}[1]{\hyperref[ex:#1]{Ex.~\ref*{ex:#1}}} %
\newcommand{\Clm}[1]{\hyperref[clm:#1]{Claim~\ref*{clm:#1}}} %
\newcommand{\Step}[1]{\hyperref[step:#1]{Step~\ref*{step:#1}}} %

\newcommand{\cA}{\mathcal{A}}

\renewcommand{\Pr}{\mathbb{P}}

\newenvironment{proofof}[1]{\noindent \textbf{Proof of #1.}}{\qed}

\usepackage{enumitem}
\usepackage[utf8]{inputenc} %
\usepackage[T1]{fontenc}    %
\usepackage{hyperref}       %
\usepackage{url}            %
\usepackage{amsfonts}       %

\usepackage[ruled,linesnumbered]{algorithm2e}
\usepackage{algorithmic}

\hypersetup{linktocpage = true, linkcolor = blue}

\DeclareMathOperator*{\argmin}{arg\,min}
\DeclareMathOperator*{\supp}{supp}

\newcommand{\skipsmall}{\vspace{4pt} \noindent}

\title{Quasipolynomial Set Reconstruction from Nearest-Neighbor Queries}

\author{
Hadley Black\thanks{Baruch College, CUNY. {\tt hadley.black@baruch.cuny.edu}}
\and 
Sneha Roy\thanks{Baruch College, CUNY. {\tt sneha.roy27@stu-mail.baruch.cuny.edu}}
\and
Daniel Soriano\thanks{Baruch College, CUNY. {\tt tristandaniel.soriano36@stu-mail.baruch.cuny.edu}} \\
}

\begin{document}

\maketitle

\begin{abstract} We study reconstruction of point-sets in the Boolean hypercube with nearest-neighbor queries: given an unknown $H \subseteq \{0,1\}^d$ of size $n$, an algorithm may query a point $q \in \{0,1\}^d$ and the oracle responds with $x \in H$ at minimum Hamming distance from $q$, breaking ties adversarially. How many such queries suffice to reconstruct $H$? This question was posed by Prabhu and Woodruff (ICML 2024), who obtained an $\exp(O(\sqrt{d\log d\log n}))$ query algorithm using two rounds of adaptivity. In this work, we obtain an algorithm with only \emph{quasipolynomial} query complexity $(nd)^{O(\log d)}$ in $O(\log d)$ rounds. Our key technical ingredient is a zooming lemma that allows us to iteratively refine a net for the hidden set.

As complementary results, we show that uniform sampling alone gives a non-adaptive, dimension-independent algorithm with query complexity $\exp(O(n))$. Finally, we give an $\Omega(n \log n)$ lower bound against adaptive, randomized algorithms via a simple construction using perfect Hamming codes. This is the first superlinear lower bound for this problem against fully adaptive algorithms.
\end{abstract}

\newpage

\section{Introduction}

The design of algorithms and data structures for computing nearest-neighbors is a topic of broad interest with applications throughout data science (e.g. see \cite{DBLP:journals/corr/abs-1806-09823} for a survey). Because of their fundamental nature, it is sensible to ask what can be done given access to a black-box oracle that answers nearest-neighbor queries. This leads to a myriad of questions at the intersection of query learning \cite{DBLP:journals/ml/Angluin87} and computational geometry. For example, prior work has used such queries to cluster data \cite{DBLP:journals/dcg/Har-PeledKMR16}, estimate aggregate statistics of hidden point sets \cite{DBLP:conf/kdd/DalviKMR11}, and reconstruct planar Voronoi diagrams \cite{DBLP:conf/esa/DickersonEG10}. In this work, we study what is perhaps the most basic such problem one can consider: \emph{exact reconstruction of the underlying point-set}. Concretely, given a hidden set $H \subseteq \{0,1\}^d$ of $n \leq 2^d$ points in the $d$-dimensional hypercube, an algorithm may query a point $q \in \{0,1\}^d$, to which the oracle responds with a point $h \in H$ with minimum Hamming distance $d(q,h) = \lVert q - h\rVert_1$, breaking ties adversarially. \[\textit{How many nearest neighbor queries are needed to reconstruct $H$ exactly?}
\]This problem was introduced by \cite{PW24} and recent work \cite{BS26} considers this question in continuous, compact spaces. Since each query learns at most one new point in $H$, an immediate lower bound is $\Omega(n)$. On the other hand, since querying $q \in H$ forces the oracle to return $q$, exhaustively querying the domain yields $O(2^d)$. From an algorithm design perspective, the goal is to select queries in order to force the oracle to reveal new, undiscovered points in $H$, as often as possible. Since $O(2^d)$ is a trivial bound, the interesting regime is when the hidden set is relatively small. Hence, our discussion focuses on the regime $n \leq \mathrm{poly}(d)$.

Prabhu and Woodruff obtained the first non-trivial upper bound of $\exp(\widetilde{O}(\sqrt{d}))$ queries \cite{PW24} using two rounds of adaptivity\footnote{We say an algorithm uses $r$ rounds of adaptivity if its queries are made in $r$ batches $Q_1,\ldots,Q_r$, such that the selection of $Q_j$ can only depend on the oracle's responses to the previous queries $Q_1 \cup \cdots \cup Q_{j-1}$.}. In contrast, \cite{BS26} showed that in the $d$-dimensional Euclidean ball, $\exp(\Omega(d))$ queries are needed, even to learn $n=2$ hidden points. In general normed spaces, the maximum spherical code size, or the \emph{kissing number}, determines the query complexity (when the domain is a worst-case compact subset of the space). Therefore, the result of Prabhu and Woodruff already demonstrates that the Boolean hypercube exhibits significant specialized structure for this problem, making it a natural target for further study.

The key insight underlying the algorithm of \cite{PW24} is that the oracle's responses $Z \subseteq \{0,1\}^d$ to a uniform random set of $\smash{\exp(\widetilde{O}(\sqrt{d}))}$ queries forms a $O(\sqrt{d})$-net for $H$, with high probability. That is, the hidden set $H$ is covered by a union of $O(\sqrt{d})$-radius balls around the points in $Z$. Once this net is formed, one can recover $H$ by exhaustively querying the remaining $\smash{n \cdot \exp(\widetilde{O}(\sqrt{d}))}$ candidate points, yielding a $\smash{\exp(\widetilde{O}(\sqrt{d}))}$ query algorithm using two rounds of adaptivity. \emph{Can additional rounds of adaptivity improve this bound?}

\subsection{Our Results} 

The main question left open by \cite{PW24} is whether $H$ can be recovered with $\mathrm{poly}(d)$ queries. In this paper we make significant progress on this question, obtaining a \emph{quasipolynomial} $\exp(O(\log^2 d))$ query algorithm. In particular, we use adaptivity to select targeted queries to iteratively refine a net more efficiently than uniform sampling. In fact, we obtain a general $r$-round algorithm: uniform random queries discover an initial coarse net, $r-2$ rounds are used to iteratively refine the net with targeted queries, and a final round exhaustively queries the remaining candidates to recover $H$. Taking the number of rounds to be as large as possible in our algorithm yields a $\exp(O(\log^2 d))$ query bound. Specifically, we prove the following.

\begin{theorem} [Quasipolynomial adaptive algorithm] \label{thm:main} There is a randomized algorithm that recovers an arbitrary $n$-point hidden set with success probability $1-1/\mathrm{poly}(n,d)$ using 
$(nd)^{O(\log d)}$
nearest-neighbor queries. In general, for every $1 \leq r \leq O(\log d)$, there is an algorithm using $r$ rounds of adaptivity with query complexity 
$(nd)^{O\left(d^{1/r} \log d\right)}$.
\end{theorem}

We provide a more detailed discussion of our techniques in \Cref{sec:tech-overview}, and a complete proof in \Cref{sec:main}. Next, we observe that simply selecting uniformly random queries yields a non-adaptive, dimension-independent algorithm. For example, when $n = O(1)$, we obtain a non-adaptive $O(1)$ query algorithm. 

\begin{theorem} [Dimension-independent non-adaptive algorithm] \label{thm:NA} For every $d,n \geq 1$, there is a non-adaptive, randomized algorithm that recovers an arbitrary $n$-point hidden set in $\{0,1\}^d$ with success probability $1-1/\mathrm{poly(n)}$ using $O(4^n \log n)$ nearest-neighbor queries. \end{theorem}

Note that \Cref{thm:NA} does not contradict the $\exp(\Omega(d))$ non-adaptive lower bound due to \cite{PW24}, as they use $\Omega(d)$ points to construct their hard instance. In general, \cite{PW24} obtain lower bounds for algorithms using restricted adaptivity; namely $r$-round algorithms require $\exp(\Omega(d^{1/3^{r-1}}))$ queries. However, their lower bound is only non-trivial for $r = O(\log \log d)$ rounds. Our last result obtains the first lower bound against fully adaptive algorithms that improves (modestly) on the trivial information-theoretic bound.

\begin{theorem} [Superlinear lower bound] \label{thm:LB} For an infinite range of values $n,d$, any adaptive, randomized algorithm that reconstructs every $n$-point set $H \subseteq \{0,1\}^d$ with success probability at least $2/3$ must use $\Omega(n \log n)$ queries. \end{theorem}

Despite the significant improvement from a subexponential to quasipolynomial upper bound obtained in this work, the precise query complexity of this problem remains wide open. In particular, it remains completely possible that a dimension-independent $\mathrm{poly}(n)$, or even $O(n \cdot \mathrm{polylog}(n))$, query algorithm exists. 

\subsection{Technical Overview} \label{sec:tech-overview}

We now provide a high-level overview of our main algorithm from \Cref{thm:main}, focusing on the regime of $n \leq \mathrm{poly}(d)$ for simplicity. We use the following notion of an $R$-net.

\begin{definition} [$R$-nets] \label{def:R-net} Given a set $H \subseteq \{0,1\}^d$ and a distance $R \geq 0$, we say that a set $Z \subseteq \{0,1\}^d$ is an \emph{$R$-net for $H$} if for every $h \in H$, we have $d(h,Z) \leq R$. \end{definition}

Our algorithm works by constructing and iteratively improving a net for the hidden set $H$ over $r$ rounds. For the sake of a clear discussion, we will focus on how we obtain an $\exp(\widetilde{O}(d^{1/3}))$ query algorithm in $r=3$ rounds, which has the following structure:
\begin{enumerate}
    \item Let $Z_1 \subseteq H$ be the query responses from a set of $\exp(\widetilde{O}(d^{1/3}))$ uniform random queries from $\{0,1\}^d$. We argue that with high probability $Z_1$ is a $\widetilde{O}(d^{2/3})$-net for $H$. (See \Cref{lem:initial-net}.) This step generalizes the analysis of \cite{PW24}.
    \item Let $Y \subseteq H$ denote the query responses from a set of $\exp(\widetilde{O}(d^{1/3}))$ random queries sampled at a specific fixed distance $k$ from each $z \in Z_1$, individually. (We will discuss the specific value $k$ later.) We argue that with high probability, $Z_2 = Z_1 \cup Y$ is an $\widetilde{O}(d^{1/3})$-net for $H$. (See \Cref{lem:inductive-net}.) This is our main technical contribution. 
    \item In the last round, we query every point at distance at most the final net radius, $\widetilde{O}(d^{1/3})$, from $Z_2$. This recovers $H$.  
\end{enumerate}
The extension to $r \geq 3$ rounds follows from taking $\exp(\widetilde{O}(d^{1/r}))$ queries in each phase, and repeating step (2) at most $r-2$ times. We discuss the limitation of $r \leq O(\log d)$ later in this section.

\paragraph{The Prabhu-Woodruff algorithm and finding an initial net.} Let $x \in H$ be any hidden point, and let 
\[
H_{>R}(x) = \{x' \in H \colon d(x,x') > R\}.
\]
A key insight of \cite{PW24} is that as long as the algorithm queries some $q_x \in \{0,1\}^{d}$ such that $d(q_x,x) < \min_{x' \in H_{>R}(x)}d(q_x,x')$, then the oracle's response to this query must be at distance at most $R$ from $x$. Therefore, if a set of queries achieves this for all $x \in H$, then the oracle's responses $Z \subseteq H$ form an $R$-net for $H$. In particular, the query $q_x$ must \emph{simultaneously} favor $x$ over all points $x'$ at distance greater than $R$. The idea now is to choose a set $Q \subset \{0,1\}^{d}$ of uniform random queries, bound the failure probability of this event for a specific $x \in H$, and take a union bound over all such points. 

Let $|Q| = \exp(\Theta(a))$ for a parameter $a$ and let $x = 0^d$, without loss of generality. A \emph{typical} random point has distance $\approx d/2 \pm \sqrt{d}$ to $x$, while the \emph{closest} query $q_x \in Q$ (with minimum $|q_x|$) satisfies $|q_x| \leq \frac{d}{2} - \Omega(\sqrt{da})$ with high probability. Now, fix $x'$ with $|x'| \gg d/a$ and note that $q_x$ is at least as close to $x'$ as to $x$ iff $q_x$ has a $1$ at at least half of $x'$-s $1$-coordinates. By symmetry, this random variable may be analyzed by fixing $\supp(q_x)$ and randomizing $\supp(x')$. Since we condition on $|q_x|/d \leq (\frac{1}{2} - \Omega(\sqrt{a/d}))$ the expectation of this overlap is 
\[
\mathbb{E}_{q_x}\big[|\supp(x') \cap \supp(q_x)|\big] \leq |x'|\left(\frac{1}{2} - \Omega(\sqrt{a/d})\right).
\]
Thus, for a failure to occur, the overlap with $x'$ has to deviate by $|x'|\Omega(\sqrt{a/d})$ above its expectation. By standard concentration bounds this occurs with probability at most $\exp(-\Omega(|x'|a/d))$. Thus, if we assume $|x'| = d(x,x') \geq (d/a) \mathrm{poly log}(nd)$, we obtain the desired bound with sufficient slack to union bound all failure probabilities. We make this argument formal in \Cref{sec:initial-net}.

Setting $a \approx \sqrt{d}$ therefore obtains a $\widetilde{O}(\sqrt{d})$-net, leaving $n \cdot \exp(\widetilde{O}(\sqrt{d}))$ remaining points to query. This is the algorithm of \cite{PW24}. For our $3$-round algorithm, in step (1) above we set $a = d^{1/3}$ and obtain a $\widetilde{O}(d^{2/3})$-net. Intuitively, one could now try to find a way to use the $\exp(\widetilde{O}(\sqrt{d}))$ algorithm of \cite{PW24} as a black-box, replacing $d$ with $R = \widetilde{O}(d^{2/3})$. However, there is no clear way to do this, as the new restricted domain is a union of $R$-radius Hamming balls, which has significantly different geometry than the $R$-dimensional hypercube.

\paragraph{Our main technical ingredient: the zooming lemma.} The goal now is to improve the $\approx d^{2/3}$-net $Z_1$ to a $\approx d^{1/3}$-net with a budget of only $\exp(\widetilde{O}(d^{1/3}))$ second-round queries. Again, let $x \in H \setminus Z_1$ be a so-far undiscovered point and let $z_x \in Z_1$ be a discovered point covering $x$; that is, $d(x,z_x) \lesssim d^{2/3}$. Without loss of generality, let us assume $z_x = 0^d$ is the origin, and hence $|x| \lesssim d^{2/3}$. The goal is to sample $\exp(\widetilde{O}(d^{1/3}))$ queries "around" $z_x$ and argue that the closest such query to $x$, $q_x$, will satisfy $d(q_x,x) < d(q_x,x')$ for all competing $x' \in H$ such that $d(x,x') \gtrsim d^{1/3}$. \emph{What is the right distance from $z_x$ to sample queries?}

A tempting first try is to sample queries at distance $\approx d^{2/3}$ (equal to the current net radius) from $z_x$. However, this fails for the following simple reason. Suppose $|x| = d^{2/3}$ lies on the boundary of this ball. Observe that 
\[
\mathbb{E}_q[|\supp(q) \cap \supp(x)|] = d^{2/3} \cdot \frac{d^{2/3}}{d} = d^{1/3} 
\]
and so the expected distance is $\mathbb{E}_q[d(q,x)] = (2-o(1))d^{2/3}$, whereas $d(q,z_x) = |q| = d^{2/3}$. Therefore, $z_x$ itself is closer to the query than $x$ as long as $d(q,x)$ above does not deviate by $\Omega(d^{2/3})$ from its mean. Since $q,x$ are both $d^{2/3}$-sparse, this deviation occurs with probability at most $\exp(-\Omega(d^{2/3}))$, which is far too rare for our budget. In fact, the same argument shows any $o(d)$ sampling distance fails. On the other hand, sampling at the uniform distance $d/2 \pm O(\sqrt{d})$ cannot induce a sufficiently strong agreement bias on the 0-coordinates of $x$, even if the query agrees with all of its 1-coordinates. As we will see, this necessitates choosing a sampling layer sufficiently smaller, i.e. $(1/2-\eta)d$ for some $\eta = \omega(d^{-1/2})$. We will make this more rigorous in the following paragraphs and derive the correct $\eta$. 

Again suppose $|x| = d^{2/3}$ and $|z_x| = 0$. Suppose that somehow we are able to generate a query $q_x$ which agrees with $x$ on each coordinate independently with a biased probability $1/2 + \eta$. Then, for a competing point $x'$ with $d(x,x') = \ell \gtrsim d^{1/3}$, we would have $\mathbb{E}_{q_x}[d(q_x,x') - d(q_x,x)] = 2\eta \ell$ and so for $x'$ to be favored, this difference must deviate from its expectation by $\Omega(\eta \ell)$ whereas it typically deviates by $O(\sqrt{\ell})$. Thus, intuitively, we need $2\eta \ell \gg \sqrt{\ell}$ which is achieved by setting $\eta \gg d^{-1/6}$. More concretely standard concentration bounds imply this failure probability is bounded by $\exp(-\Omega(\eta^2\ell))$ and setting $\eta = \Theta(\sqrt{\log(nd)} \cdot d^{-1/6})$ allows sufficient slack for a union bound.

Now, we must be able to generate the biased query $q_x$ described above \emph{without knowing} $x$. I.e. we would like $q_x$ to agree with $x$ on at least a $(1/2+\eta)$-fraction of its 1-coordinates, and similarly on its 0-coordinates. Consider sampling from the Hamming layer $k = (1/2-2\eta)d$. Since $x$ is $d^{2/3}$-sparse, we automatically get the desired overlap on $x$-s $0$-coordinates. Note that this is precisely where the uniform sample distance $d/2 \pm \sqrt{d}$ fails. At the same time the $1$-coordinate overlap has mean
\[
\mathbb{E}_{q}[|\supp(q) \cap \supp(x)|] = \frac{|x|}{d} \cdot (1/2-2\eta) d = |x|(1/2-2\eta).
\]
Thus we would like $q_x$ to deviate from the above by $\Omega(\eta|x|)$. Standard hypergeometric anti-concentration shows that this deviation occurs with probability at least $\mathrm{poly}(d^{-1}) \cdot \exp(-O(\eta^2|x|))$. Since $|x| \lesssim d^{2/3}$ and $\eta \leq \widetilde{O}(d^{-1/6})$, we have $\eta^2|x| \leq O(d^{1/3}\log(nd))$. Thus, taking $\exp(O(d^{1/3}\log(nd)))$ such queries will yield at least one with the desired overlap. Conditioned on this overlap size with $x$, the closest sampled query $q_x$ is uniformly distributed within the 1-coordinates and within the 0-coordinates of $x$, allowing the desired concentration argument to go through.

\paragraph{Generalizing beyond $3$ rounds, and the quasipolynomial query boundary in our approach.} In summary the previous two paragraphs demonstrate the following two competing requirements on $\eta$ in general. Suppose our current net radius is $R$ which we want to improve to $R' < R$ using a query budget $\exp(O(a))$. 
\begin{itemize}
    \item \emph{Requirement 1:} $\eta \cdot R' \gtrsim \sqrt{R' \log (nd)}$, i.e. $\eta^2R' \gtrsim \log(nd)$. This makes the probability of the $\eta$-biased query $q_x$ favoring any $x'$ with $d(x,x') > R'$ sufficiently small.
    \item \emph{Requirement 2:} $\eta^2R \lesssim a$. This allows us to obtain a $\eta$-biased point towards $x$ with high probability within the stated query budget.
\end{itemize}
Requirement 2 forces $\eta \lesssim \sqrt{a/R}$ and requirement 1 then forces $R' \gtrsim \eta^{-2} \log(nd) \gtrsim \frac{R \log(nd)}{a}$. Thus, we can improve our net by a factor $\approx d^{1/r}$ using one round of $\exp(O(d^{1/r}\log(nd)))$ queries.

We remark that our current analysis of the zooming lemma cannot improve the net radius to $o(\log (nd))$. Since $\eta = O(1)$ is required for the above argument, requirement 1 immediately implies $R' = \Omega(\log(nd))$. This causes the final exhaustive-querying round to incur $(nd)^{O(\log (d))}$ query complexity. Therefore, our optimized query complexity bound is quasipolynomial.

\subsection*{AI Disclosure}

This work was aided by interactions with ChatGPT 5.6 Sol. Prior to these interactions, we had sketched the design and analysis of the $r$-round algorithm (\Cref{thm:main}). The missing component was choosing the precise sampling distance for the zooming lemma (\Cref{lem:inductive-net}) analysis to go through. The main contribution of the LLM was identifying the correct distance parameter and assisting with the ensuing proof of the lemma. Our secondary results \Cref{thm:NA} and \Cref{thm:LB} were discovered by the LLM. All proofs and exposition have been written by the authors. We take full responsibility for all results, proofs, and references.

\section{Quasipolynomial Algorithm} \label{sec:main}

In this section we prove our main result, \Cref{thm:main}. The final proof is given in \Cref{sec:alg-final-proof}, which relies on \Cref{lem:initial-net} and \Cref{lem:inductive-net}, which we prove in \Cref{sec:initial-net} and \Cref{sec:inductive-net}, respectively.

\subsection{Preliminaries}

We let $\mathsf{Hyp}(D,k,s)$ denote the hypergeometric distribution with parameters $0 \leq s,k \leq D$. That is, if $A \subseteq [D]$ where $|A| = s$, then $Y \sim \mathsf{Hyp}(D,k,s)$ is distributed as $Y = |S \cap A|$ where $S$ is a uniform random $k$-element subset of $[D]$. Note that
\[
\Pr_{Y \sim \mathsf{Hyp}(D,k,s)}[Y= j] = \frac{\binom{s}{j}\binom{D - s}{k-j}}{\binom{D}{k}} \quad \text{ and } \quad \mathbb{E}_{Y \sim \mathsf{Hyp}(D,k,s)}[Y] = \frac{sk}{D}.
\]
We use $\mathsf{Bin}(D,p)$ to denote the binomial distribution with $D$ trials and success probability $p$. The following lemma provides concentration and anti-concentration bounds for binomial and hypergeometric distributions needed for our proofs. 

\begin{lemma}[Binomial and hypergeometric (anti)-concentration]\label{lem:prob}
\leavevmode
\begin{enumerate}[label=\textup{(\roman*)}]
\item (Binomial anti-concentration.) \label{item:bin-lower} Let $B\sim\mathsf{Bin}(D,1/2)$ and $1\le b\le D/4$ where $D \geq 4$. Then
\begin{equation}
\Pr\left[B\le D/2-\tfrac14\sqrt{Db}\right]\geq 0.1 \cdot D^{-1} \cdot e^{-b}.
\end{equation}
\item (Hypergeometric anti-concentration.) \label{item:hyp-lower} Let $Y \sim \mathsf{Hyp}(D,k,s)$, where
\[
1\le s\le D/4,\quad 0<\eta\le1/16,\quad \text{ and }\quad 1/2 - 3\eta \leq k/D \leq 3/4.
\]
Then
\begin{equation}
\Pr\big[Y\ge(1/2+\eta)s\big]
\geq D^{-2} \cdot e^{-512\eta^2s-48}.
\end{equation}
\item (Hypergeometric concentration I.) \label{item:hyp-upper-I} Let $Y \sim \mathsf{Hyp}(D,k,s)$ where $s \geq 1$. Then, for every $t\ge0$,
\begin{equation}
\Pr\left[\left|Y-\frac{ks}{D}\right| \geq t\right]\le2e^{-\frac{2t^2}{s}}.
\end{equation}
\item (Hypergeometric concentration II.) \label{item:hyp-upper-II} Let $Y_1 \sim \mathsf{Hyp}(D_1,k_1,s_1)\text{, } Y_2 \sim \mathsf{Hyp}(D_2,k_2,s_2)$ be independent hypergeometric random variables where $s_1 + s_2 > 0$. Then, for every $t \geq 0$,
\begin{equation}
\Pr\left[\left(Y_1-\frac{k_1s_1}{D_1}\right)-\left(Y_2-\frac{k_2s_2}{D_2}\right) \leq -t\right]\le 4e^{-\frac{t^2}{2(s_1 + s_2)}}.
\label{eq:difference}
\end{equation}
\end{enumerate}
\end{lemma}

\Cref{lem:prob}\ref{item:hyp-upper-I} is a standard tail bound for hypergeometric distributions \cite{hoeffding1963probability} and \cref{item:hyp-upper-II} follows from \cref{item:hyp-upper-I} by a union bound. Since the anti-concentration bounds \cref{item:bin-lower} and \cref{item:hyp-lower} are less standard, we give full proofs in \Cref{sec:probability-bounds-proof} for completeness.

\subsection{Building an Initial Coarse Net} \label{sec:initial-net}

Recall the notion of an $R$-net from \Cref{def:R-net}. The following lemma shows that the query responses to a uniform set of $\exp(O(a))$ points form an $\widetilde{O}(d/a)$-net for the hidden set. This lemma generalizes the analysis in \cite{PW24}, Section 3.1. 

\begin{lemma}[Nets from uniform queries]\label{lem:initial-net} Let $H \subseteq \{0,1\}^d$ be an arbitrary hidden set of $n$ points, let $L \geq \log(4n^2d)$, and let $a \in [32L, d/4]$. Let $Q$ be a set of $\lceil \exp(2a) \rceil$ independent uniform samples from $\{0,1\}^d$, and let $Z \subseteq H$ be the responses from the nearest neighbor oracle upon querying every point in $Q$. Then, 
\begin{align}
    \Pr_Q\Big[Z \text{ is a } R\text{-net for } H\Big] \geq 1-e^{-2L} ~\text{ where }~ R = \frac{32dL}{a}.
\end{align}
\end{lemma}

\begin{proof}
Fix an $x \in H$. Among the queries in $Q$, let $q_x=\argmin_{q\in Q} d(q,x)$ be the closest query to $x$. In case of ties, we let $q_x$ be the first sample in $Q$ attaining the minimum distance. We first give a probabilistic upper bound on the distance $d(q_x,x)$.  

\begin{claim} \label{clm:close_qx} Given $x \in H$, let  $\mathcal{E}_{\mathsf{close}}(x)$ denote the good event that $d(q_x,x) \leq \frac{d}{2} - \frac{1}{4}\sqrt{da}$. Then, 
\[
\Pr_Q[\mathcal{E}_{\mathsf{close}}(x)] \geq 1-e^{-4L}.
\]
\end{claim}

\begin{proof} Since each $q \in Q$ is uniform random in $\{0,1\}^d$, the distance $d(q,x)$ is distributed as $\mathsf{Bin}(d,\frac{1}{2})$. Therefore, by \Cref{lem:prob}\ref{item:bin-lower}, each $q \in Q$ satisfies
\[
    \Pr_{q}\left[d(q,x) \leq \frac{d}{2}-\frac{1}{4}\sqrt{da}\right] \geq 0.1d^{-1}e^{-a}.
\]
Since the queries in $Q$ are independent, the probability that every $q \in Q$ exceeds this distance is at most
\[
    \left(1 - 0.1d^{-1}e^{-a}\right)^{|Q|} \leq 
    \exp\left(-|Q|\cdot0.1d^{-1}e^{-a}\right).
\]
Therefore, to ensure this probability is at most $e^{-4L}$, it suffices to have
\[
    |Q| \geq \frac{4L}{0.1d^{-1}e^{-a}}=40Lde^a.
\]
Since $L \geq \log(4n^2d) \geq \ln(d)$ and $a \geq 32L$, we have $\ln(d) \leq L \leq a/32$. Thus,
\[
    40Lde^a \le \frac{40a}{32}\cdot\exp\left(\frac{a}{32}+a\right) < \exp(2a) \leq |Q|,
\]
and this completes the proof of \Cref{clm:close_qx}. \end{proof}

We now condition on the event $\cE_{\mathsf{close}}(x)$ from \Cref{clm:close_qx} and bound the probability that there exists some point $x'\in H$ where $d(x,x') > R = \frac{32dL}{a}$ satisfying $d(q_x,x')\le d(q_x,x)$. Observe that if no such point exists, then every nearest neighbor of $q_x$ must lie within distance $R$ of $x$. Consequently, a failure to cover $x$ in the $R$-net around $Z$ can occur only if these conditions are satisfied. 

\begin{claim} \label{clm:badx'} Let $x,x' \in H$ such that $d(x,x') > R$. Let $\cB_{x,x'}$ denote the bad event that $d(q_x,x') \leq d(q_x,x)$. Then, 
\[
\Pr_{Q}\Big[\cB_{x,x'} ~|~ \cE_{\mathsf{close}}(x)\Big] \leq 2e^{-4L}.
\]
\end{claim}

\begin{proof} Since the samples in $Q$ are uniform random, we may assume without loss of generality that $x = 0^d$. Let $w = d(q_x, x) = |q_x|$, which we assume satisfies $w \leq \frac{d}{2} - \frac{1}{4}\sqrt{da}$ by conditioning on $\cE_{\mathsf{close}}(x)$. Since $q_x$ is selected based only on its distance to $x$, the support $\operatorname{supp}(q_x)$ is a uniformly random $w$-subset of $[d]$. Let $x' \in H$ be a point at distance $\ell = d(x, x') = |\supp(x')| > R$. If $I = |\supp(q_x) \,\cap \, \supp(x')|$, then $I \sim \mathsf{Hyp}(d, \ell, w)$. Observe now that the distance between $q_x$ and $x'$ can be written as 
\[
    d(q_x,x') = w+\ell-2I
\]
and it follows that %
\[
    d(q_x,x') - d(q_x,x) = (w+\ell-2I) -w =\ell-2I.
\]
Therefore, $d(q_x,x') \leq w$ if and only if $I \geq \ell/2$. Recall that, conditioned on $d(q_x,x) = w$, we have $I \sim\mathsf{Hyp}(d, \ell, w)$ which has mean $\mathbb{E}[I] = \ell w/d$. Thus, the failure event $I \geq \ell/2$ requires a large deviation of $I$ from its mean. In particular,
\[
    d(q_x, x') \leq w ~\Longleftrightarrow~ I \geq \ell/2 ~\implies~ |I - \mathbb{E}[I]| \geq \ell/2 - \mathbb{E}[I] =\ell\left(\frac{1}{2}-\frac{w}{d}\right) \geq \frac{\ell}{4} \sqrt{\frac{a}{d}}.
\]
The last inequality above used our upper bound on $w$. Since $\mathsf{Hyp}(d,\ell,w)$ and $\mathsf{Hyp}(d,w,\ell)$ have the same distribution, we may apply \Cref{lem:prob}\ref{item:hyp-upper-I}. Therefore, %
\begin{align} \label{eq:xx'-bound}
        \Pr_Q\left[\cB_{x,x'} ~|~ \cE_{\mathsf{close}}(x) \right] &\leq \Pr\left[ I \ge \frac{\ell}{2} ~\Big|~ \cE_{\mathsf{close}}(x) \right] \leq 2\exp\left(\frac{-2(\frac{\ell}{4}\sqrt{\frac{a}{d}})^2}{\ell}\right) \leq 2\exp\left(-\frac{a\ell}{8d}\right)
\end{align}
and since $\ell > R = \frac{32dL}{a}$, the RHS in \cref{eq:xx'-bound} is upper bounded as
\[
    2\exp\left(-\frac{a\ell}{8d}\right) < 2\exp\left(-\frac{a}{8d}\left(\frac{32dL}{a}\right)\right) 
            = 2\exp\left(-4L\right)
\]
and this completes the proof of \Cref{clm:badx'}. \end{proof}

We now complete the proof of \Cref{lem:initial-net} by using the above claims and a union bound. First, suppose that for every pair $x, x' \in H$ where $d(x,x') > R$, the event $\cB_{x,x'}$ (defined in \Cref{clm:badx'}) does not occur. That is, $d(q_x,x) < d(q_x,x')$ for all $x' \in H$ where $d(x,x') > R$. This implies that the oracle's response to the query $q_x$ \emph{must} be a point in $H$ at distance at most $R$ from $x$. Therefore, the oracle's responses $Z \subseteq H$ to the query set $Q$ are an $R$-net for $H$. Thus, %
\begin{align*}
    \Pr_Q\Big[Z \text{ is not an } R\text{-net for } H \Big] &\leq \Pr_Q\left[~\bigcup_{\substack{x,x' \in H \colon \\ d(x,x') > R}}\cB_{x,x'}\right] \nonumber \\
    &\leq \sum_{\substack{x,x' \in H \colon \\ d(x,x') > R}} \Big(\Pr_Q[\neg \cE_{\mathsf{close}}(x)] + \Pr_Q[\cB_{x,x'} ~|~ \cE_{\mathsf{close}}(x)]\Big) \leq n^2 3e^{-4L} < e^{-2L}.
\end{align*}
The second to last step follows from \Cref{clm:close_qx} and \Cref{clm:badx'}. This completes the proof of \Cref{lem:initial-net}. \end{proof}

\subsection{Net Refinement} \label{sec:inductive-net}

The following lemma is the main technical ingredient behind our quasipolynomial query algorithm in \Cref{thm:main}. It shows that if $Z \subseteq H$ is an $R$-net for $H$, then the union of $Z$ and the oracle's responses to $\exp(O(a))$ random queries at distance $d/2-\Theta(d\sqrt{a/R})$ from each $z \in Z$ form a $\widetilde{O}(R/a)$-net for $H$ with high probability. 

\begin{lemma} [Zooming Lemma]\label{lem:inductive-net} Let $H \subseteq \{0, 1\}^d$ be an arbitrary hidden set of $n$ points and let $Z \subseteq H$ be an $R$-net for $H$, where $R \le d/4$. Let $L \ge \log(4n^2 d)$, $a \in [2048L, R/16]$, and let $Q$ be a set of $\lceil \exp(3a) \rceil$ independent uniform samples around each $z \in Z$ from the layer
\[
    \mathcal{L}(z, k) = \left\{ q \in \{0, 1\}^d : d(q, z) = k \right\},
\]
where
\[
    k = \left\lfloor \left(\frac{1}{2} - 2\eta\right)d \right\rfloor \quad \text{and} \quad \eta = \frac{1}{16} \sqrt{\frac{a}{R}}.
\]
Let $Y \subseteq H$ be the set of points returned by the nearest neighbor oracle upon querying every point in $Q$, and let $Z' = Z \cup Y$. Then,
\begin{equation}
    \Pr_Q\left[Z' \text{ is an } R'\text{-net for } H\right] \ge 1 - e^{-2L} \text{ where } R' = \frac{2048RL}{a}.
\end{equation}
\end{lemma}

\begin{proof} %
Fix an undiscovered point $x \in H \setminus Z$. Since $Z$ is an $R$-net for $H$, there exists a point $z_x \in Z$ that satisfies $d(x,z_x) \leq R$. Let $Q' \subseteq Q$ denote the queries sampled from $\mathcal{L}(z_x,k)$. Since $Q'$ consists of uniform random samples from a fixed layer around $z_x$, we may assume without loss of generality that $z_x = 0^d$. Let $s = |\operatorname{supp}(x)| \leq R$. Then, for any query $q \in Q'$ sampled from the layer $ \mathcal{L}(0,k)$, let 
\begin{align} \label{eq:overlap-RV}
    X(q)=|\operatorname{supp}(q) \cap \operatorname{supp}(x)|
\end{align}
denote the number of overlapping 1-coordinates of $q$ and $x$. Since $|\supp(q)|=k$, we have
\[
    d(q,x)=k+s-2X(q).
\]
Let $q_x = \argmin_{q \in Q'} d(q,x)$ denote the closest such sample to $x$. In case of ties, we let $q_x$ be the first sample in $Q'$ attaining the minimum distance. Note that since $k$ and $s$ are fixed, $q_x$ also maximizes $X(q)$ over $Q'$. We first give a probabilistic upper bound on the distance $d(q_x,x)$. Recall the definitions of $\eta$ and $k$ in the lemma statement.

\begin{claim}\label{clm:close_overlap}
    Given $x \in H$, let $\mathcal{E}_{\mathsf{close}}(x)$ denote the good event that $d(q_x,x)\leq k-2\eta s$. Then, 
    \[
        \Pr_Q[\mathcal{E}_{\mathsf{close}}(x)] \geq 1-e^{-4L}.
    \]
\end{claim}
\begin{proof}
Since each $q \in Q'$ is sampled uniformly from $\mathcal{L}(0,k)$, the overlap $X(q)$ is distributed as $\mathsf{Hyp}(d,s,k)$. Since $\mathsf{Hyp}(d,s,k)$ and $\mathsf{Hyp}(d,k,s)$ have the same distribution, we may apply \Cref{lem:prob}\ref{item:hyp-lower}. Thus, each $q \in Q'$ satisfies
\[
    \Pr_q\left[X(q)\ge\left(\frac12+\eta\right)s\right] \geq d^{-2}e^{-512\eta^2s-48} \geq d^{-2}e^{-2a-48}.
\]
The second inequality follows from $\eta^2=a/256R$ and $s\leq R$. Since the queries in $Q'$ are independent, the probability that every $q \in Q'$ fails to satisfy this overlap bound is at most
\[
    (1-d^{-2}e^{-2a-48})^{|Q'|} \leq \exp(-|Q'| \cdot d^{-2}e^{-2a-48})
\]
Therefore, to ensure this probability is at most $e^{-4L}$, it suffices to have
\[
    |Q'| \geq 4Ld^2e^{2a+48}.
\]
As in the proof of \Cref{lem:initial-net}, since $L\geq\log(4n^2d)$ and $a\geq 2048L$, we have $\ln(d) \leq L \leq a/2048$. Thus, 
\[
    4Ld^2e^{2a+48}\leq \frac{4a}{2048}\cdot \exp\left({\frac{2a}{2048}}+2a+48\right)\leq \exp(3a) \leq |Q'|,
\]
Since $q_x$ maximizes $X(q)$ over $Q'$, it satisfies the overlap bound when at least one query in $Q'$ does, which occurs with probability at least $1-e^{-4L}$. As a result, we get
\[
    d(q_x,x) \leq k+s-2\left(\frac{1}{2}+\eta\right)s =k-2\eta s, 
\]
and this completes the proof of \Cref{clm:close_overlap}.
\end{proof}
We now condition on the event $\mathcal{E}_{\mathsf{close}}(x)$ from \Cref{clm:close_overlap} and bound the probability that there exists some point $x'\in H$ with $d(x,x')>R'=\frac{2048RL}{a}$ satisfying $d(q_x,x')\le d(q_x,x)$. Observe that if no such point exists, then every nearest neighbor of $q_x$ must lie within distance $R'$ of $x$. Consequently, a failure to cover $x$ can occur only if these conditions are satisfied.

\begin{claim}\label{clm:badx'-overlap}
    Let $x \in H \setminus Z$ and $x' \in H$ such that $d(x,x') > R'$. Let $\mathcal{B}_{x,x'}$ denote the bad event that $d(q_x,x') \leq d(q_x,x)$. Then, 
    \[
        \Pr\left[\mathcal{B}_{x,x'} | \mathcal{E}_{\mathsf{close}}(x)\right] \leq 4e^{-4L}.
    \]
\end{claim}

\begin{proof} Recall the random variable $X(\cdot)$ defined in \cref{eq:overlap-RV}. Let $j = X(q_x)$, which we assume satisfies $j\ge\left(\frac12+\eta\right)s$ by conditioning on $\mathcal{E}_{\mathsf{close}}(x)$. It follows that
\begin{equation}\label{eq:I_-bound}
    \frac{j}{s}\ge\frac12+\eta.
\end{equation}
Moreover, since $k\le(\frac12-2\eta)d$,
\begin{equation}\label{eq:I_+bound}
    \frac{k-j}{d-s} \leq 
    \frac{(\frac{1}{2}-2\eta)d-(\frac{1}{2}+\eta)s}{d-s} =
    \frac{1}{2}-\eta\frac{2d+s}{d-s} \leq
    \frac{1}{2}-2\eta.
\end{equation}
These inequalities will be useful for bounding the conditional probabilities below.

Since $q_x$ is selected based only on its distance to $x$, the set $\supp(q_x) \, \cap \, \supp(x)$ is a uniformly random $j$-subset of $\supp(x) = [s]$, while the set $\supp(q_x) \, \cap \, \overline{\supp(x)}$ is an independently and uniformly random $k-j$ subset of $\overline{\supp(x)} = [d] \setminus [s]$. Let $x'\in H$ be an arbitrary point at distance $\ell=d(x,x')>R'$. Define
\[
    \begin{aligned}
        &m_-=|\supp(x)\setminus\supp(x')|,\\
        &m_+=|\supp(x')\setminus\supp(x)|
    \end{aligned}
\]
so that $m_-$ counts the number of coordinates where only $x$ has a 1, and $m_+$ counts the number of coordinates where only $x'$ has a 1. It follows that $\ell=d(x,x')=m_-+m_+$. We then define
\[
    \begin{aligned}
        &I_-=|\supp(q_x)\cap (\supp(x)\setminus\supp(x'))|, \\
        &I_+=|\supp(q_x)\cap (\supp(x')\setminus\supp(x))|.
    \end{aligned}
\]
$I_-$ counts the coordinates where $q_x$ agrees with $x$ but not $x'$, while $I_+$ counts the coordinates where $q_x$ agrees with $x'$ but not $x$. Conditional on $j = X(q_x)$, these random variables are independent and distributed by
\[
    \begin{aligned}
        &I_- \sim \mathsf{Hyp}(s,m_-,j),\\
        &I_+ \sim \mathsf{Hyp}(d-s,m_+,k-j).
    \end{aligned}
\]
with conditional expectations 
\[ 
    \begin{aligned}
        &\mathbb E[I_-\mid j]=m_-\left(\frac{j}{s}\right)\geq m_-\left(\frac{1}{2}+\eta\right),\\
        &\mathbb E[I_+\mid j]=m_+\left(\frac{k-j}{d-s}\right)\leq m_+\left(\frac{1}{2}-2\eta\right).
    \end{aligned}
\]
where the inequalities come from \cref{eq:I_-bound} and \cref{eq:I_+bound}.
Recall that $d(q_x,x) = k + s - 2j$. Replacing $x$ with $x'$ changes the number of 1-coordinates by $m_+-m_-$ and the overlap with $q_x$ by $I_+ - I_-$. Thus, 
\[
    \begin{aligned}
        d(q_x,x')
        &=k+s-2j+(m_+-m_-)-2(I_+-I_-)\\
        &=d(q_x,x)+(m_+ -2I_+)+(2I_--m_-).        
    \end{aligned}
\]
It follows that 
\[
    d(q_x,x')-d(q_x,x) =(2I_--m_-)+ (m_+ -2I_+).
\]
Taking conditional expectations, we get
\[
    \begin{aligned}
        \mathbb{E}[d(q_x,x')-d(q_x,x)\mid j]
        &=(2\mathbb{E}[I_-\mid j]-m_-)+(m_+-2\mathbb{E}[I_+\mid j])\\
        &\geq 2\eta m_-+4\eta m_+\\
        &\geq 2\eta(m_-+m_+)\\
        &=2\eta\ell.
    \end{aligned}
\]
Therefore, the failure event $d(q_x,x')\le d(q_x,x)$ requires the difference of distances to deviate below its mean by at least $2\eta\ell$. In particular, 
\[
    d(q_x,x')\le d(q_x,x) \implies (I_--\mathbb E[I_-\mid j]) -(I_+-\mathbb E[I_+\mid j]) \leq -\eta\ell.
\]
Since the hypergeometric distribution is symmetric in its last two parameters, we can write $I_-\sim\mathsf{Hyp}(s,j,m_-)$ and $I_+\sim\mathsf{Hyp}(d-s,k-j,m_+)$. Applying \Cref{lem:prob}\ref{item:hyp-upper-II} with $t =\eta\ell$, we obtain
\begin{equation}\label{eq:xx'-diffbound}
    \Pr\left[d(q_x,x') \leq d(q_x,x)\, |\, j\right] \leq
    4\exp\left(-\frac{\eta^2\ell^2}{2(m_-+m_+)}\right) = 
    4\exp\left(-\frac{\eta^2\ell}{2}\right).
\end{equation}
Since $\ell > R' = \frac{2048RL}{a}$ and $\eta^2=a/256R$, the RHS of \cref{eq:xx'-diffbound} can be further bounded to
\[
    4\exp\left(-\frac{\eta^2\ell}{2}\right) <
    4\exp\left(-\frac{a}{512R}\cdot\frac{2048RL}{a} \right) =
    4\exp(-4L),
\]
which completes the proof of \Cref{clm:badx'-overlap}.
\end{proof}

We now complete the proof of \Cref{lem:inductive-net} by using the above claims and a union bound. First, suppose that for every pair $x, x' \in H$ where $d(x,x') > R'$, the event $\cB_{x,x'}$ (defined in \Cref{clm:badx'-overlap}) does not occur. That is, $d(q_x,x) < d(q_x,x')$ for all $x' \in H$ where $d(x,x') > R'$. This implies that the oracle's response to the query $q_x$ \emph{must} be a point in $H$ at distance at most $R'$ from $x$. Therefore, the oracle's responses $Y \subseteq H$ to the query set $Q$, together with the existing net $Z$, form an $R'$-net $Z' = Z\cup Y$ for $H$. Thus,
\begin{align*}
    \Pr_Q\Big[Z' \text{ is not an } R'\text{-net for } H \Big] &\leq \Pr_Q\left[~\bigcup_{\substack{x\in H \setminus Z,\ x'\in H \colon \\ d(x,x') > R'}}\cB_{x,x'}\right] \nonumber \\
    &\leq \sum_{\substack{x\in H \setminus Z,\ x'\in H \colon \\ d(x,x') > R'}} \Big(\Pr_Q[\neg \cE_{\mathsf{close}}(x)] + \Pr_Q[\cB_{x,x'} ~|~ \cE_{\mathsf{close}}(x)]\Big) \leq n^2 5e^{-4L} < e^{-2L}.
\end{align*}
The second to last step follows from \Cref{clm:close_overlap} and \Cref{clm:badx'-overlap}. This completes the proof of \Cref{lem:inductive-net}. \end{proof}

\subsection{The $r$-Round Algorithm} \label{sec:alg-final-proof}

We now combine \Cref{lem:initial-net} and \Cref{lem:inductive-net} to prove \Cref{thm:main}. Our algorithm constructs an initial coarse net for $H$ using uniform random queries and iteratively refines the net using the zooming lemma. Once the radius is sufficiently small, we recover $H$ by exhaustively querying the remaining candidate points.

\skipsmall
Fix an integer $r \geq 2$. Let
\[
    L = \log(100n^2d^3r)
    \qquad \text{and} \qquad
    a = 4096Ld^{1/r}.
\]
Define the initial radius $R_1$ and subsequent radii
$R_j$, for $2 \leq j \leq r-1$, by
\[
    R_1 = \frac{32dL}{a},
    \qquad
    R_j = \frac{2048R_{j-1}L}{a}.
\]
Our goal is to construct, after each net-building round $j$, a set $Z_j \subseteq H$ that is an $R_j$-net for $H$. Observe that
\[
    \frac{2048L}{a} = \frac{1}{2d^{1/r}},
\]
and hence the radii satisfy
\[
    R_1 > R_2 > \cdots > R_{r-1}.
\]
We first describe the algorithm and verify that the conditions of \Cref{lem:initial-net} and \Cref{lem:inductive-net} are satisfied whenever they are applied.

\paragraph{Round 1: Constructing the initial net.} We first verify that our choice of parameters satisfies the conditions of \Cref{lem:initial-net}. By our choice of $L$ and since $d^{1/r} \geq 1$, we have 

\[
    L \geq \log(4n^2d)
    \qquad \text{and} \qquad
    a = 4096Ld^{1/r} \geq 4096L \geq 32L.
\]
If $a > d/4$, then $d < 4a$. In this case, we can recover $H$ by exhaustively querying the entire hypercube using $2^d \leq \exp(O(a))$ queries. There is no need to construct or refine a net in this case. Therefore, we assume $a \leq d/4$ and hence all conditions of \Cref{lem:initial-net} are satisfied.

Let $Q_1$ be a set of $\lceil \exp(2a) \rceil$ independent uniform samples from $\{0,1\}^d$ and let $Z_1 \subseteq H$ be the set of distinct responses from the nearest-neighbor oracle. By \Cref{lem:initial-net}, the set $Z_1$ is an $R_1$-net for $H$ with failure probability at most $e^{-2L}$, where 
\[
    R_1 = \frac{32dL}{a}
        = \frac{32dL}{4096Ld^{1/r}}
        = \frac{d^{1-1/r}}{128}.
\]
Observe that $R_1 \leq d/4$, so the initial radius satisfies the radius condition of \Cref{lem:inductive-net}.

\paragraph{Rounds 2 through $r-1$: Refining the net.} We now consider a round $2 \leq j \leq r-1$. Suppose that after round $j-1$, the set $Z_{j-1} \subseteq H$ is an $R_{j-1}$-net for $H$. We now apply \Cref{lem:inductive-net} to refine the current net. Recall that the lemma requires
\[
    2048L \leq  a \leq R_{j-1}/16
    \qquad \text{and} \qquad
    R_{j-1} \leq d/4.
\]
By our choice of $a$, we have 
\[
    a = 4096Ld^{1/r} \geq 4096L \geq 2048L
\]
and since the radii are decreasing, we also have $R_{j-1} \leq R_1 \leq d/4$. Hence, the remaining condition for applying 
\Cref{lem:inductive-net} is that $a \leq R_{j-1}/16$, or equivalently,
\begin{align} \label{eq:early-stop-condition}
    R_{j-1} \geq 16a.
\end{align}
If this \emph{is not} satisfied, i.e. if $R_{j-1} < 16a$, then we simply proceed to the final exhaustive search round, and hence use only $j < r$ rounds. Note that in this case, by our choice of $a$, we have $R_{j-1} \leq O(Ld^{1/r})$. 

Thus, we now assume $R_{j-1} \geq 16a$. For each $z \in Z_{j-1}$, we make $\lceil \exp(3a) \rceil$ independent uniform queries from the layer
\[
    \mathcal{L}(z, k_j)
    = \{q \in \{0,1\}^d : d(q,z)= k_j\}
\]
where, as in \Cref{lem:inductive-net},
\[
    k_j = \left\lfloor
    \left(\frac{1}{2}-2\eta_j\right)d
    \right\rfloor
    \qquad\text{and} \qquad
    \eta_j = \frac{1}{16}
    \sqrt{\frac{a}{R_{j-1}}}.
\]
Let $Y_j \subseteq H$ be the set of points returned by the nearest-neighbor oracle in round $j$, and let $Z_j = Z_{j-1} \cup Y_j$. Conditioning on the success of the previous rounds, we conclude by \Cref{lem:inductive-net} that $Z_j$ is an $R_j$-net for $H$ with failure probability at most $e^{-2L}$, where
\[
    R_j = \frac{2048R_{j-1}L}{a}
        = \frac{R_{j-1}}{2d^{1/r}} = \frac{d^{1-j/r}}{128 \cdot 2^{j-1}} < d^{1-j/r}
\]
and hence, $R_{r-1} < d^{1/r}$. In conclusion, if the refinement phase completes using fewer than the budgeted rounds (due to \cref{eq:early-stop-condition} not being satisfied), or if it uses all budgeted rounds, the refinement phase returns a final net with radius $R \leq O(Ld^{1/r})$. This is of course conditioned on the success of all such rounds, which we will account for later in the proof.

\paragraph{Final round: Exhaustive search.} Let $Z$ denote the final net and let $R \leq O(Ld^{1/r})$ denote its radius. Assuming the success of the previous net-building rounds, $Z$ is an $R$-net for $H$. Hence, for every $h \in H$, there exists some $z \in Z$ such that $d(h,z) \leq R$. Define the Hamming ball
\[
    B(z,R) = \{q \in \{0,1\}^d : d(q,z) \leq R\}.
\]
In the final round, we query every point in
\[
    \bigcup_{z \in Z} B(z,R) \supseteq H.
\]
Therefore, every hidden point $h \in H$ is queried in the final round. Since $d(h,h)=0$ and no other distinct hidden point has distance zero from $h$, the nearest-neighbor oracle must return $h$. Therefore, conditioned on the net-building rounds succeeding, the final round recovers $H$ exactly. The algorithm uses at most $r$ rounds of adaptivity.

\paragraph{Bounding the failure probability.} By \Cref{lem:initial-net} and \Cref{lem:inductive-net}, each round prior to the final one fails with probability at most $e^{-2L}$. By a union bound, the algorithm fails with probability at most $re^{-2L}$. Substituting our choice of $L$, we obtain
\[
    \Pr[\text{failure}] \leq re^{-2L}
    = \frac{r}{(100n^2d^3r)^2}
    = \frac{1}{10000n^4d^6r}
    \leq \frac{1}{10000n^4d^6}.
\]
Therefore, the algorithm succeeds with probability at least $1-1/\operatorname{poly}(n,d)$, as claimed.

\paragraph{Query complexity.} In the first round, the algorithm makes $\lceil \exp(2a) \rceil = \exp(O(a))$ queries. If $a > d/4$, we instead query the entire hypercube, which also requires at most $\exp(O(a))$ queries.
In each refinement round $j$, we make $\lceil \exp(3a) \rceil$ queries for each $z \in Z_{j-1}$. Since $Z_{j-1} \subseteq H$, we have $|Z_{j-1}| \leq n$. Thus, each refinement round requires at most $n\exp(O(a))$ queries. Since there are at most $r-2$ refinement rounds, the total number of queries made during refinement is at most
\[
    (r-2)n\exp(O(a))
    = (r-2)n\exp(O(Ld^{1/r})).
\]

In the final round, we query every point in the union of Hamming balls of radius $R$ centered at
the points in $Z$. Let
\[
    \operatorname{Vol}(d,R)
    = \sum_{i=0}^{\lfloor R \rfloor} \binom{d}{i}
\]
denote the volume of a Hamming ball of radius $R$ in the hypercube of dimension $d$. Since $|Z| \leq n$, the number of queries in the final round is at most $n\operatorname{Vol}(d, R)$.
Using the inequality $\binom{d}{i} \leq d^i$, we obtain
\[
    \operatorname{Vol}(d,R)
    \leq \sum_{i=0}^{\lfloor R \rfloor} d^i
    \leq (d+1)^{\lfloor R \rfloor}
    \leq \exp(O(R\log d)).
\]
Since $R = O(Ld^{1/r})$, the final round requires at most
\[
    n\operatorname{Vol}(d,R)
    \leq n\exp(O(Ld^{1/r}\log d))
\]
queries.
Combining the query bounds from all three stages, the total number of queries is at most
\begin{align} \label{eq:query-bound}
    \exp(O(Ld^{1/r})) + (r-2)n\exp(O(Ld^{1/r})) + n\exp(O(Ld^{1/r}\log d)) \leq rn\exp(O(Ld^{1/r}\log d)).
\end{align}
Since $r = O(\log d)$, we have $L = \log(100n^2d^3r) = O(\log(nd))$. Moreover, the factor $rn$ can be absorbed into the exponential term. Hence, the total query complexity is at most
\[
    \exp(O(d^{1/r}\log d\log(nd)))
    = (nd)^{O(d^{1/r}\log d)}.
\]
For the case $r=1$, we can recover $H$ by exhaustively querying the entire hypercube using $2^d$ queries. This completes the proof of our claimed $r$-round query complexity in \Cref{thm:main}. Finally, choosing $r=\lceil \log d \rceil$ gives $d^{1/r} \leq e$,
obtaining the claimed quasipolynomial query complexity $(nd)^{O(\log d)}$. This completes the proof of \Cref{thm:main}.

\section{Dimension-independent Algorithm}

In this section we prove \Cref{thm:NA}. The core of the proof is the following lemma.

\begin{lemma} \label{lem:random} Let $X \subset \{0,1\}^d$ be a set of $|X| = m$ points and $y \in \{0,1\}^d \setminus X$. If $z$ is a uniform random point in $\{0,1\}^d$, then 
\[
\Pr_z\left[\forall x \in X\text{, } d(z,y) < d(z,x)\right] \geq 4^{-m}\text{.}
\]
\end{lemma}
\begin{proof} Since $z$ is a uniform random point, by rotational symmetry we may assume without loss of generality that $y = 0^d$. For each $x \in X$, we then have
\[
d(z,x) = |z| + |x| - 2|z \cap x| \text{ and } d(z,y) = |z| \text{.}
\]
Therefore, 
\[
d(z,y) < d(z,x) ~\Longleftrightarrow~ |z \cap x| < |x|/2\text{.}
\]
Now, for each $x \in X$, let $\cE_x$ denote the \emph{good event} that $|z \cap x| < |x|/2$. Our goal is to lower bound the probability of the intersection $\cap_{x \in X} \cE_x$. We start by bounding the probability of each individual event.

\begin{claim} \label{clm:Ex-bound} For each $x \in X$, $\Pr_{z}[\cE_x] \geq 1/4$. \end{claim}

\begin{proof} Since $z$ is a uniform random point, we have $z_i = 1$ with probability $1/2$ for each $i \in [d]$, independently. Thus, 
\[
|z \cap x| = \sum_{i \in \mathrm{supp(x)}} z_i
\]
is simply a sum of $|x|$ independent Bernoulli random variables which has expectation $|x|/2$. Thus, $\Pr_{z}[\cE_x]$ is minimized when $|x| = 2$, which gives $\Pr_{z}[\cE_x] = \Pr[|z \cap x| = 0] = 1/4$. This completes the proof. \end{proof}

Now, unfortunately, the $\cE_x$'s are not independent events. However, they are positively correlated, and so we can make use of the Harris-FKG inequality. 

\begin{definition} For two points $x,y \in  \{0,1\}^d$ we write $x \preceq y$ if $x_i \leq y_i$ for all $i \in [d]$. An event $\cA \subseteq \{0,1\}^d$ is called \emph{downward closed} if $y \in \cA$ implies $x \in \cA$ for all $x \preceq y$. \end{definition}

\begin{theorem} [Harris--FKG inequality \cite{Har60,FKG71}] \label{thm:FKG} Let $\cA,\cB \subseteq \{0,1\}^d$ be two downward closed events. Under the uniform probability measure on $\{0,1\}^d$, we have $\Pr[\cA \cap \cB] \geq \Pr[\cA] \Pr[\cB]$.
\end{theorem}

We first observe that the events $\cE_x$ are downward closed. To see this, observe that if $|z \cap x| < |x|/2$, then flipping any $1$-coordinate in $z$ to a $0$ preserves the inequality. Therefore, by applying \Cref{thm:FKG} and \Cref{clm:Ex-bound}, we obtain
\begin{align}
    \Pr_z\left[\bigcap_{x \in X} \cE_x\right] \geq \prod_{x \in X} \Pr_{z}\left[\cE_x\right] \geq 4^{-|X|} = 4^{-m}
\end{align}
which completes the proof. \end{proof}

We now use \Cref{lem:random} to obtain our non-adaptive algorithm. Note that \Cref{thm:NA} follows from setting $\delta = 1/\mathrm{poly}(n)$ in the following theorem.

\begin{theorem} There is a \emph{non-adaptive} randomized algorithm that learns $n$ hidden points with probability $1-\delta$ using $4^n \ln(n/\delta)$ queries. \end{theorem}

\begin{proof} We sample a set $Q \subseteq \{0,1\}^d$ of $s$ independent uniform random queries. We will choose $s$ later. Let $H \subseteq \{0,1\}^d$ denote the hidden set of points we are trying to learn. For each $y \in H$, let $\cE_y$ denote the event that some $z \in Q$ satisfies $d(z,y) < d(z,x)$ for all $x \in H \setminus \{y\}$. I.e. some query is closer to $y$ than to all other points in $H$. Observe that if $\cE_y$ occurs for all $y \in H$, then we successfully recover the set $H$. 

First, by \Cref{lem:random}, for a single random sample $z$, we have
\[
\Pr_z[d(z,y) < d(z,x) \text{ for all } x\in H \setminus \{y\}] \geq 4^{-(n-1)} > 4^{-n}\text{.}
\]
Therefore, the probability the good event $\cE_y$ \emph{does not occur} after all $s$ samples, is bounded by
\[
\Pr_Q\Big[\overline{\cE_y}\Big] \leq (1-4^{-n})^s ~\implies~ \Pr_Q\Big[\exists y \in H \colon \overline{\cE_y} \Big] \leq n \cdot (1-4^{-n})^s
\]
by a union bound, and so setting $s = 4^n \cdot \ln (n/\delta)$, we get
\[
\Pr_Q\Big[\exists y \in H \colon \overline{\cE_y} \Big] \leq \delta
\]
and this completes the proof. \end{proof}

\begin{remark} For every $m \leq d$, there is a set $X \subset \{0,1\}^d$ of $|X| = m$ points and a point $y \notin X$ such that 
\[
\Pr_z[d(z,y) < d(z,x)\text{ for all } x \in X] = 2^{-m} \text{.}
\]
That is, \Cref{lem:random} is somewhat tight.  
\end{remark}
\begin{proof} Let $y = 0^d$ and $X = \{e_i \colon i\leq m\}$. Then $d(z,0^d) < d(z,e_i)$ if and only if $z_i = 0$. Therefore, 
\[ 
\Pr_z[d(z,0^d) < d(z,e_i)\text{ for all } i \leq m] = \Pr_{z}[z_i = 0 \text{ for all } i \leq m] = 2^{-m}.
\]
\end{proof}

\section{Superlinear Lower Bound}

In this section we prove \Cref{thm:LB}. More specifically, we prove the following.

\begin{theorem} Let $m \geq 2$ and $d \geq 2^m-1$ be integers, and set $n = 2^{2^m-m-1}+1$. Any adaptive, randomized algorithm that reconstructs every hidden set $H\subseteq\{0,1\}^d$ of size $n$ with probability at least $2/3$, under adversarial tie-breaking, has worst-case query complexity $\Omega(n\log n)$. \end{theorem}

\begin{proof} We begin by proving the theorem when $d=2^m - 1$ and $n = 2^{d-m} + 1$. We use the following standard construction of a $1$-perfect Hamming code due to \cite{Hamming1950}.

\begin{lemma}[\cite{Hamming1950}]
\label{lem:covering-code} Let $d \geq 1$ be of the form $d=2^m - 1$ for some $m \geq 1$. Then, there exists a set $B \subseteq \{0,1\}^d$ of size
$|B| = \frac{2^d}{d+1} = 2^{d-m}$ such that for every $x \in \{0,1\}^d$, there exists $y \in B$ where $d(x,y) \leq 1$. \end{lemma}

Let $B$ be a set satisfying the properties of
\Cref{lem:covering-code}. That is, $|B| = 2^{d-m}$ and $d(x,B) \leq 1$ for all $x \in \{0,1\}^d$. To complete the construction, the hidden set $H$ is simply $B$ along with one additional unknown hidden point $z \in \{0,1\}^d \setminus B$. That is, the algorithm knows that $B \subset H$ and it must recover the single point $z$. We argue that $\Omega(n \log n)$ queries are needed to do so, where $n = |B| + 1$. Formally, let
\[
    H_z = B \cup \{z\}.
\]
The lower bound follows from the fact that for any query $q \in \{0,1\}^d \setminus \{z\}$, the oracle may respond with a point $y \in B$. First, if the algorithm queries $q \in B$, then $q \in H_z$ and so the oracle returns $q$. %
Next, suppose the algorithm queries $q \in \{0,1\}^d \setminus B$ where $q \neq z$. By \Cref{lem:covering-code}, there exists $y \in B$ such that $d(q,y) \leq 1$. Therefore, we have $d(q,y) \leq 1 \leq d(q,z)$ and thus the oracle may return $y \in B$ as a nearest neighbor without revealing $z$. Note that this relies on the oracle's ability to break ties adversarially. This model choice is consistent with prior work, namely \cite{PW24}. 

By the above argument, until the algorithm queries $q = z$ itself, the adversary can answer every query using only points in $B$. Therefore, determining $z$ is an unstructured search problem over 
\[
2^{d} - |B| = d(n-1) \geq \Omega(n \log n)
\]
elements, implying that $\Omega(n \log n)$ queries are needed by any adaptive, randomized algorithm that succeeds with constant probability. This completes the proof when $d=2^m - 1$ and $n = \frac{2^d}{d+1} + 1 = 2^{d-m} + 1$ for an integer $m$.

\paragraph{Generalizing to arbitrary $d \geq 2^m-1$.} Let $d' = 2^m - 1$. We can simply use the above construction embedded in a $d'$-dimensional subcube $S$ of $\{0,1\}^d$. If a query $q \in \{0,1\}^d \setminus S$ is made outside of the subcube, then as long as the projection $q_S \neq z$, then we have $d(q,B) \leq d(q,z)$, as before and the lower bound continues to hold. This establishes that $\Omega(n \log n)$ queries are needed. \end{proof}

\bibliographystyle{alpha}
\bibliography{biblio}

\appendix

\section{(Anti)-Concentration Bounds: Proof of \Cref{lem:prob}} \label{sec:probability-bounds-proof}

Our proof uses the following information theoretic quantities for $p \in [0,1], q \in (0,1)$:
\begin{itemize}
    \item (Entropy of Bernoulli distributions.) $h(p) = -p \ln p - (1-p)\ln(1-p)$.
    \item (KL divergence of Bernoulli distributions.) $\mathrm{KL}(p \Vert q) = p \ln(p/q) + (1-p)\ln((1-p)/(1-q))$.
\end{itemize}

\noindent In the above, we use the convention $0 \ln 0 = 0$. Note that $h(p) = \ln 2 - \mathrm{KL}(p \lVert 1/2)$. We use the following facts. 

\begin{fact} [\cite{CoverThomas2006}, Example 11.1.3, Eq. (11.40)] \label{fact:bin-bound} For any positive integers $N \geq 1$ and $0 \leq j \leq N$, we have
\[
\frac{e^{Nh(j/N)}}{N+1} \leq \binom{N}{j} \leq e^{Nh(j/N)}.
\]
\end{fact}

\begin{fact} \label{fact:KL-bound} For any $p \in [0,1],q \in (0,1)$, we have
\[
\mathrm{KL}(p \Vert q) \leq \frac{(p-q)^2}{q(1-q)}.
\]
\end{fact}
\begin{proof} Let $\chi^2(p,q)$ denote the $\chi^2$-divergence of the $\mathsf{Ber}(p)$, $\mathsf{Ber}(q)$ distributions, which has a standard simplified formula $\chi^2(p,q) = \frac{(p-q)^2}{q(1-q)}$. By Lemma 2.7 of \cite{Tsybakov2009}, $\mathrm{KL}(p \Vert q) \leq \chi^2(p,q)$, which completes the proof. \end{proof}

\begin{proofof}{\Cref{lem:prob}\ref{item:bin-lower}} Set
\begin{align} \label{eq:j-def}
  j=\left\lfloor\frac D2-\frac14\sqrt{Db}\right\rfloor %
\end{align}

Using \Cref{fact:bin-bound}, we obtain
\begin{align} \label{eq:binomial-mass}
  \Pr[B=j]=2^{-D}{D \choose j} \geq \frac{\exp\bigl(Dh(j/D)-D\ln 2\bigr)}{D+1} = \frac{\exp\bigl(-D \cdot \mathrm{KL}((j/D)\|1/2)\bigr)}{D+1}.
\end{align}
The last equality uses $\mathrm{KL}(p\|1/2)=\ln 2-h(p)$.
Using \Cref{fact:KL-bound}, \cref{eq:j-def}, $b \leq D/4$, and $D \geq 4$ yields %
\begin{align*}
  D\cdot\mathrm{KL}\left(\frac{j}{D}\Big\|\frac{1}{2}\right)
  &\leq 4D\left(\frac{j}{D}-\frac{1}{2}\right)^2 \\
  &\leq 4D\left(\frac{1}{4} \sqrt{b/D} + \frac{1}{D}\right)^2 \\
  &\leq 4D\left(\frac{b}{16D} + \frac{1}{4D} + \frac{1}{D^2}\right) \leq \frac{b}{4} + 2.
\end{align*}

\noindent Substituting this inequality into
\cref{eq:binomial-mass} shows that
\[
  \Pr_{B \sim \mathsf{Bin}(D,1/2)}\left[B \leq \frac{D}{2}-\frac{1}{4}\sqrt{Db}\right]
  \geq \Pr[B=j] \geq \frac{e^{-b/4-2}}{D+1} \geq \frac{\exp(-b)}{10D}.
\]
completing the proof. \end{proofof}

\vspace{5pt}

\begin{proofof}{\Cref{lem:prob}\ref{item:hyp-lower}} Set
\begin{align} \label{eq:j-def2}
    j = \left\lceil s\left(\max\left(\frac{k}{D},\frac{1}{2} + \eta\right)\right) \right\rceil 
\end{align}
and note that
\begin{align} \label{eq:hyper-binomial}
    \Pr_{Y \sim \mathsf{Hyp}(D,k,s)}[Y \geq (1/2 + \eta)s] \geq \Pr[Y = j] = \frac{{s \choose j}{D-s \choose k-j}}{{D \choose k}}.
\end{align}
Thus, it suffices to prove the desired lower bound on the RHS of \cref{eq:hyper-binomial}. Now, define 
\begin{align} \label{eq:E}
    E = Dh\left(\frac{k}{D}\right) - s \cdot h\left(\frac{j}{s}\right) - (D-s)h\left(\frac{k-j}{D-s}\right)
\end{align}
and observe that applying \Cref{fact:bin-bound} to each binomial in the RHS of \cref{eq:hyper-binomial} yields
\begin{align}
    \Pr[Y \geq (1/2 + \eta)s] &\geq \frac{\exp\left(-E\right)}{(s+1)(D-s+1)} \geq D^{-2} \exp(-E)
\end{align}
The proof is completed by applying the following claim. \end{proofof}

\begin{claim} \label{clm:Ebound} Recall the definition of $E$ in \cref{eq:E}. We have $E \leq 512\eta^2s + 48$. \end{claim}

\begin{proof} First, we expand $Dh(k/D)$ as follows:

\begin{align}
    Dh(k/D) &= - k \ln(k/D)-D(1-k/D)\ln(1-k/D) \nonumber \\
    &= -\left[s \cdot \frac{j}{s} + (D-s) \cdot \frac{k-j}{D-s}\right] \ln\left(\frac{k}{D}\right) - \left[s \cdot \left(1-\frac{j}{s}\right) + (D-s) \cdot \left(1-\frac{k-j}{D-s}\right)\right] \ln\left(1-\frac{k}{D}\right). \nonumber 
\end{align}
Then, we may rewrite $E$ as: 
\begin{align} \label{eq:E-bound1}
    E &= s \left[ -h\left(\frac{j}{s} \right)-\frac{j}{s}\ln\left(\frac{k}{D}\right) - \left(1-\frac{j}{s}\right)\ln\left(1-\frac{k}{D}\right) \right] \nonumber \\
    &+ (D-s) \left[ -h\left(\frac{k-j}{D-s} \right)-\frac{k-j}{D-s}\ln\left(\frac{k}{D}\right) - \left(1-\frac{k-j}{D-s}\right)\ln\left(1-\frac{k}{D}\right) \right] \nonumber \\
    &= s \cdot \mathrm{KL}\left(\frac{j}{s} \Bigg\lVert \frac{k}{D}\right) + (D-s) \cdot \mathrm{KL}\left(\frac{k-j}{D-s} \Bigg\lVert \frac{k}{D}\right).
\end{align}
For brevity, we define $\delta = j/s - k/D$. Note that $j/s = k/D + \delta$ and 
\begin{align}
    \frac{k-j}{D-s} = \frac{\frac{k}{D}(D-s+s)-j}{D-s} = \frac{k}{D} + \frac{ks}{D(D-s)} - \frac{j}{D-s} = \frac{k}{D}-\frac{s}{D-s} \delta \text{.}
\end{align}
Applying \Cref{fact:KL-bound} in \cref{eq:E-bound1} and substituting the above yields
\begin{align} \label{eq:E-final}
    E \leq \frac{s\left(\frac{j}{s}-\frac{k}{D}\right)^2 + (D-s)\left(\frac{k-j}{D-s}-\frac{k}{D}\right)^2}{\frac{k}{D}\left(1-\frac{k}{D}\right)} = \frac{s\delta^2+\frac{s^2}{D-s}\delta^2}{\frac{k}{D}\left(1-\frac{k}{D}\right)} = \frac{sD}{D-s} \cdot \frac{\delta^2}{\frac{k}{D}\left(1-\frac{k}{D}\right)} \leq 32s \delta^2. 
\end{align}
The last inequality uses $s \leq D/4$ and $1/4 \leq k/D \leq 3/4$. We now obtain a bound on $\delta$. \\

Recall the definition of $j$ in \cref{eq:j-def2}. If $k/D \geq 1/2 + \eta$, then we have $j = \lceil sk/D\rceil \leq sk/D + 1$ and so $\delta := \frac{j}{s} - \frac{k}{D} \leq 1/s$. Thus, $E \leq 32/s \leq 32$ and the bound holds. Now suppose that $k/D \leq 1/2 + \eta$. Recall that we assume $k/D \geq 1/2 - 3\eta$. Therefore, we have
\begin{align}
    \delta := \frac{j}{s} - \frac{k}{D} \leq \frac{1}{2}+\eta + \frac{1}{s} - \frac{k}{D} \leq 4\eta + \frac{1}{s}
\end{align}
and in conclusion, using \cref{eq:E-final}, we have 
\[
E \leq 32 s(4\eta + 1/s)^2 = 512 \eta^2 s + 256\eta + 32/s \leq 512\eta^2 s + 48
\]
where the last step used $\eta \leq 1/16$ and $s \geq 1$. This completes the proof of \Cref{clm:Ebound}. (Note that the constants in the above calculations can be further optimized, but we have not made an effort to do so in the interest of brevity). \end{proof}

\begin{proofof}{\Cref{lem:prob}\ref{item:hyp-upper-I}} This bound follows from Hoeffding's inequality and its extension to sampling without replacement. See Theorems 1 and 4 from \cite{hoeffding1963probability}. 

\end{proofof}

\begin{proofof}{\Cref{lem:prob}\ref{item:hyp-upper-II}} If either $s_1 = 0$ or $s_2 = 0$, the statement follows immediately from \cref{item:hyp-upper-I}. Thus, let us assume, $s_1,s_2 > 0$. For $i \in \{1,2\}$, let $Y_i \sim \mathsf{Hyp}(D_i,k_i,s_i)$ and 
\[
Z_i = Y_i - \mathbb{E}[Y_i] = Y_i - \frac{k_is_i}{D_i}.
\]
By a union bound and applying \Cref{lem:prob}\ref{item:hyp-upper-I}, we have
\begin{align*}
    \Pr[Z_1 - Z_2 \leq -t] &\leq \Pr[Z_1 \leq -t/2] + \Pr[Z_2 \geq t/2] \nonumber \\
    &\leq \Pr[|Z_1| \geq t/2] + \Pr[|Z_2| \geq t/2] \nonumber\\
    &\leq 2 \exp\left(-\frac{t^2}{2s_1}\right) + 2 \exp\left(-\frac{t^2}{2s_2}\right) \leq 4 \exp\left(-\frac{t^2}{2(s_1 + s_2)}\right)
\end{align*}
as claimed. The last inequality simply follows from $s_i \leq s_1 + s_2$. \end{proofof}

\end{document}